\documentclass[
  aps, prb, twocolumn, superscriptaddress, floatfix,
  amsmath, amssymb, longbibliography
]{revtex4-2}

\usepackage{graphicx}
\usepackage{bm}
\usepackage{color}
\usepackage{float}
\usepackage[colorlinks=true,allcolors=blue]{hyperref}

\graphicspath{{./}}

\newcommand{\kv}{\bm{k}}
\newcommand{\vv}{\bm{v}}
\newcommand{\ws}{\omega_s}
\newcommand{\eps}{\varepsilon}

\begin{document}

\title{Theory of free-electron radiation in time-varying media}

\author{Ayan Nussupbekov}
\email{nussupbekov\_ayan@a-star.edu.sg}
\affiliation{
Institute of Advanced Intelligence and Computing, Agency for Science, Technology, and Research (A*STAR), 1 Fusionopolis Way, No. 16-16 Connexis, Singapore 138632.
}

\author{Juan-Feng Zhu}
\affiliation{Science, Mathematics and Technology (SMT), Singapore University of Technology and Design (SUTD), 8 Somapah Road, Singapore 487372.}

\author{Ping Bai}
\affiliation{
Institute of Advanced Intelligence and Computing, Agency for Science, Technology, and Research (A*STAR), 1 Fusionopolis Way, No. 16-16 Connexis, Singapore 138632.
}


\author{Lin Wu}
\email{lin\_wu@sutd.edu.sg}
\affiliation{Science, Mathematics and Technology (SMT), Singapore University of Technology and Design (SUTD), 8 Somapah Road, Singapore 487372.}

\begin{abstract}
Free-electron radiation is fundamental to many areas of physics, with applications ranging from particle physics and microscopy to nanophotonics. Previous studies have primarily considered free-electron radiation in media with spatially varying material properties. Here, we present a theory of free-electron radiation in a time-varying but spatially homogeneous medium, whose permittivity changes smoothly in time. Each transverse Fourier component of the displacement field obeys a driven-oscillator equation, with a natural frequency determined by the time-dependent medium and a source frequency $\ws=\kv\!\cdot\!\vv$ fixed by the charge velocity. For a hyperbolic-tangent (tanh) time-dependent modulation of the reciprocal permittivity we solve the equation exactly
for a moving charge, in terms of generalized hypergeometric ${}_3F_2$
functions.  Full-wave simulations agree with the exact analytical result.  By choosing different temporal permittivity profiles, our framework can reproduce a range of temporal analogs of conventional radiation mechanisms in time varying medium. For slow switching, the radiation is controlled by the smoothness of the temporal profile. The exact solution also applies to a Drude medium with a time-varying carrier density, where dispersion confines the radiation to wavelengths set by the plasma frequency and fast electrons continue to radiate at slower switching.
\end{abstract}

\maketitle

\section{Introduction}

Photonic time crystals (PTCs), the temporal counterparts of photonic crystals, replace spatial periodicity in permittivity with periodic temporal modulation \cite{engheta2023four,koufidis2024enhanced,koufidis2023temporal,ortega2023tutorial}. Such modulation gives rise to temporal bandgaps, mode amplification, and frequency conversion along the dispersion relation \cite{lustig2018topological,galiffi2022photonics,caloz2019spacetime,pacheco2022time,sharabi2022spatiotemporal,wang2023metasurface,koutserimpas2022parametric,pacheco2025holding,bar2025long,ptitcyn2026photonic,stengel2026spatio}. Recent studies have predicted and demonstrated a range of temporal phenomena, including time refraction and reflection \cite{morgenthaler1958velocity,fante1971transmission,fante1973propagation,moussa2023observation,mendoncca2002time,xiao2014reflection,zhou2020broadband}, temporal double-slit interference, and second-harmonic generation \cite{tirole2024second,konforty2025second,tirole2023double}. Much of this work has focused on electromagnetic-wave propagation in periodically time-modulated media.

While periodic temporal modulation has been extensively studied with light, similar principles can be explored using charged particles as probes or emitters. Unlike photons, moving charges carry a bound field that a time-varying medium can release as radiation, opening new pathways for energy and momentum exchange \cite{dikopoltsev2022light,bar2026acceleration,mendoncca2026temporal,nussupbekov2025probing,zhu2025smith}. This motivates the study of how nonstationary media interact with moving charges.

Temporal transition radiation in nonstationary media has been studied since the early work of Ginzburg and Tsytovich, with recent extensions to free-electron emission, acceleration, and superradiant radiation in photonic time crystals \cite{ginzburg1974theory,ginzburg1979several,mendoncca2026temporal,gao2024free,bar2026acceleration,nause2026superradiant}. More recently, coupling charged particles to temporally modulated media has been shown to produce exponentially amplified momentum-gap modes, analogous to Cherenkov radiation, while temporal Smith--Purcell radiation offers reduced sensitivity to near-field decay and waveform reconfigurability \cite{dikopoltsev2022light,zhu2025smith}. However, much of this research has focused on free-electron interactions with photonic time crystals, with analyses largely guided by phase-matching conditions.

Building on our previous work \cite{nussupbekov2025probing}, we investigate the interaction of a free electron with a continuously time-varying medium using an exact analytical approach, supported by finite-difference time-domain (FDTD) simulations in MEEP \cite{oskooi2010meep}.
We first consider a homogeneous, isotropic, lossless, and nondispersive medium with a scalar permittivity $\varepsilon(t)$ that varies smoothly in time. This choice allows Maxwell's equations to be decomposed into independent Fourier components, reducing the radiation problem to an ordinary differential equation for each wavevector \cite{gratus2021temporal,galiffi2025electrodynamics}. 
Our derivation begins with the displacement-field equation, which we obtain directly from Maxwell's equations while incorporating the current density of a uniformly moving charge. We then introduce a smooth temporal profile for the reciprocal permittivity, enabling an exact analytical solution to the resulting source-driven equation.

We then show that the same equation describes temporal transition, Cherenkov, and Smith–Purcell radiation, and examine how the switching profile affects the radiation.
We further extend the analysis to a dispersive medium, a Drude medium with a time-varying carrier density, for which the exact solution remains valid. Dispersion introduces a characteristic frequency, so the radiation becomes wavelength selective.

Finally, we validate the analytical results against FDTD simulations by comparing the predicted radiation as a function of switching time.

\section{Driven transverse mode of a moving charge}
\label{sec:mode}
Figure~\ref{fig:overview}(a) illustrates the two physical problems considered in this work. In the first case, there is no charge, and an incident plane wave of frequency $\omega_1$ is present before the permittivity changes. The temporal interface converts the incident wave into forward- and backward-propagating waves at a new frequency $\omega_2$. In the second case, there is no incident radiation; instead, the initial field is the bound field generated by a uniformly moving charge. The temporal interface converts part of this bound field into forward- and backward-propagating radiation, while the remaining field stays bound to the charge. 

We consider the constitutive relation
\begin{equation}
  \bm{D}(\bm{r},t)=\epsilon_0\eps(t)\bm{E}(\bm{r},t),
  \qquad
  \bm{B}(\bm{r},t)=\mu_0\bm{H}(\bm{r},t),
  \label{eq:constitutive}
\end{equation}
with permittivity $\eps$ depending only on time.  Fourier transforming Maxwell's curl equations in space gives
\begin{align}
  i\kv\times\bm{H}_{\kv} &= \bm{J}_{\kv}+\dot{\bm{D}}_{\kv},
  \label{eq:ampere-k}\\
  i\kv\times\bm{E}_{\kv} &= -\mu_0\dot{\bm{H}}_{\kv}.
  \label{eq:faraday-k}
\end{align}
Differentiating Eq.~\eqref{eq:ampere-k} with respect to time, substituting Eq.~\eqref{eq:faraday-k}, and
keeping the component transverse to $\kv$ gives
\begin{equation}
  \boxed{
  \ddot{\bm D}^{\perp}_{\kv}
  +\frac{c^2k^2}{\eps(t)}\bm D^{\perp}_{\kv}
  =-\dot{\bm J}^{\perp}_{\kv}}
  \label{eq:master-vector}
\end{equation}
for all nonzero $\kv$.  The longitudinal component is determined separately by Gauss's law and is not radiative.  Because Eq.~\eqref{eq:master-vector} is written for $\bm D^{\perp}_{\kv}$, it contains no explicit $\dot\eps/\eps$ term; the medium enters only
through the instantaneous frequency
\begin{equation}
  \Omega_k(t)=\frac{ck}{\sqrt{\eps(t)}}.
  \label{eq:Omega}
\end{equation}

For a point charge $q$ moving at constant velocity $\vv$,
\begin{equation}
  \bm J(\bm r,t)=q\vv\,\delta(\bm r-\vv t),
  \qquad
  \bm J_{\kv}(t)=q\vv\,e^{-i\ws t},
  \label{eq:J-k}
\end{equation}
where $\ws\equiv\kv \cdot \vv$ is the source frequency. Because medium is uniform in space, the source component at $\kv$ drives only the field mode with the same $\kv$; source and radiation share the wavevector and differ only in frequency.
Projecting Eq.~\eqref{eq:master-vector} onto the mode driven by the charge, along $\bm J^{\perp}_{\kv}$, yields
\begin{equation}
  \boxed{
  \ddot D_{\kv}+\Omega_k^2(t)D_{\kv}
  =S_0e^{-i\ws t}},
  \qquad
  S_0=i\ws |\bm J^{\perp}_{0,\kv}|.
  \label{eq:master}
\end{equation}
Equation~\eqref{eq:master} describes a driven oscillator with a time-dependent natural frequency and forms the foundation for the subsequent analysis.  The charge determines the source frequency $\ws$, whereas the medium modulates the natural frequency $\Omega_k(t)$. 

For a stationary medium with permittivity $\eps_j$, the particular solution is
\begin{equation}
  D^{(j)}_{\rm b}(t)
  =\frac{S_0}{\omega_j^2-\ws^2}e^{-i\ws t},
  \qquad
  \omega_j=\frac{ck}{\sqrt{\eps_j}}.
  \label{eq:bound}
\end{equation}
This is the bound field of the charge, which moves along with it and does not radiate.  Temporal modulation converts part
of it into radiation at frequency $\omega_2$. After switching from $\eps_1$ to $\eps_2$, the field is
\begin{equation}
  D_{\kv}(t)
  =\frac{S_0}{\omega_2^2-\ws^2}e^{-i\ws t}
  +A_{\kv}e^{-i\omega_2t}+B_{\kv}e^{+i\omega_2t}.
  \label{eq:post}
\end{equation}
The coefficients $A_{\kv}$ and $B_{\kv}$ are the amplitudes of the free-waves created by the modulation, propagating along $+\kv$ and $-\kv$ respectively and represent temporal transition radiation [Figure~\ref{fig:overview}(a)].

\section{Exact solution for reciprocal permittivity}
\label{sec:exact}

\begin{figure*}[t]
\centering
\includegraphics[width=\textwidth]{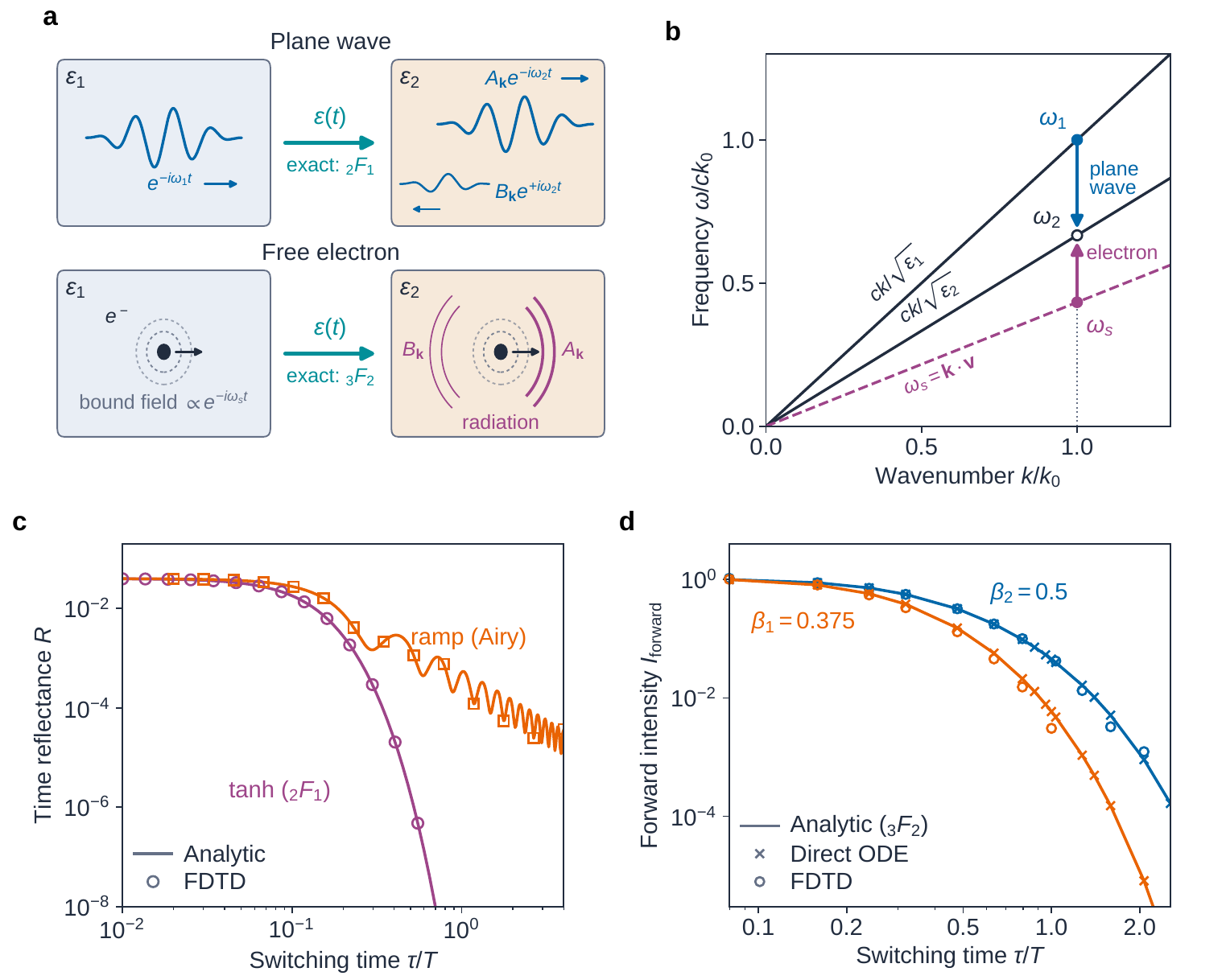}
\caption{\label{fig:overview}%
Plane waves and a free electron at a smooth temporal interface.
(a)~A temporal interface $\eps_1\to\eps_2$ converts a plane wave into a forward
($A_{\kv}$) and a backward ($B_{\kv}$) wave of the same wavevector, and
converts part of the bound field of a moving charge into forward and backward
radiation.  Both problems are solved exactly, in terms of the hypergeometric
functions indicated.
(b)~Dispersion diagram.  At fixed $k$ the plane wave goes from $\omega_1$ to
$\omega_2$ (blue arrow), and the radiation of the charge is generated from its
bound field at $\ws$ and has the same final frequency $\omega_2$ (purple
arrow).  Solid: light lines of the two media.  Dashed: source line
$\ws=\kv\cdot\vv$ for $\beta=0.5$ and an angle of $30^\circ$ between $\kv$ and
$\vv$.  Backward waves, at $-\omega_2$, are not shown.  $\eps:1\to2.25$. (c)~Time reflectance of a plane wave versus switching time for the tanh
profile of Eq.~\eqref{eq:profile} and for a linear ramp in $1/\eps$ lasting
$2\tau$, $\eps:1\to2.25$, $T=2\pi/\omega_1$.  Lines: closed forms, in terms of
${}_2F_1$ for the tanh [Eq.~\eqref{eq:R}] and Airy functions for the ramp. Markers: 1D FDTD simulations. (d) Angle-integrated forward intensity for $\beta=0.375$ and $0.5$. Lines: analytic solution; crosses: direct integration of the driven mode equation; circles: 2D FDTD.}
\end{figure*}

We now choose a profile for which Eq.~\eqref{eq:master} can be solved in closed
form.  Let
\begin{equation}
 \frac{1}{\eps(t)}=\frac{1}{\eps_1}
 +\left(\frac{1}{\eps_2}-\frac{1}{\eps_1}\right)z(t),
 \qquad
 z(t)=\frac12\left[1+\tanh\frac{t}{\tau}\right].
 \label{eq:profile}
\end{equation}
Here $\tau$ is the switching time, which sets how fast the permittivity changes.
Then
\begin{equation}
 \Omega_k^2(t)=\omega_1^2+(\omega_2^2-\omega_1^2)z(t),
 \label{eq:Omega-linear}
\end{equation}
which is the Epstein form~\cite{hayrapetyan2016electromagnetic}.  A hyperbolic-tangent (tanh)
written directly in $\eps(t)$ follows a different path between the same
endpoints and does not make $\Omega_k^2$ linear in $z$.  The reciprocal
profile is chosen for analytic tractability, and Sec.~\ref{sec:profile} shows
which results depend on this choice.

\emph{Plane waves.}  Without the charge, $S_0=0$, Eq.~\eqref{eq:master} with
the profile of Eq.~\eqref{eq:profile} was solved exactly in
Ref.~\cite{hayrapetyan2016electromagnetic}.  In our notation
$D_{\kv}=z^{\mu}(1-z)^{\nu}F(z)$, with $\mu=-i\omega_1\tau/2$,
$\nu=-i\omega_2\tau/2$ and
\begin{equation}
\begin{aligned}
  F &= {}_2F_1(a,b;c;z),\\
  a &= -i\omega_+\tau,\qquad
  b = 1-i\omega_+\tau,\qquad
  c = 1-i\omega_1\tau.
\end{aligned}
\label{eq:free-2F1}
\end{equation}
where $\omega_\pm=(\omega_2\pm\omega_1)/2$.  The incident wave at $\omega_1$
is converted into a forward and a backward wave at $\omega_2$ [blue arrow in
Fig.~\ref{fig:overview}(b)], with the time reflectance
\begin{equation}
 R=\frac{|B_{\kv}|^2}{|A_{\kv}|^2}
  =\frac{\sinh^2(\pi\omega_-\tau)}{\sinh^2(\pi\omega_+\tau)}.
 \label{eq:R}
\end{equation}
We use this known result to validate our FDTD implementation of a
time-varying medium.  One-dimensional simulations are in excellent agreement with Eq.~\eqref{eq:R}
over the whole range of switching times shown in Fig.~\ref{fig:overview}(c)
(Appendix~\ref{app:fdtd}).  They also reproduce the solution for a linear ramp
in $1/\eps$, given by Airy functions, whose reflectance decays much more
slowly than that of the tanh.

\emph{Driven solution.}  With the charge present, the field before the switch
is the bound field of Eq.~\eqref{eq:bound}, which lies on the source line 
$\ws=\kv\cdot\vv=kv\cos\theta$ in Fig.~\ref{fig:overview}(b), where $\theta$ is the angle between $\kv$ and $\vv$.  This line is below both
light lines when the electron velocity is below the Cherenkov threshold of
both media.  The wavevector is again conserved, and the temporal change
converts part of the bound field into radiation on the light line of the final
medium, at the same frequency $\omega_2$ as for the plane wave (purple arrow).

To solve Eq.~\eqref{eq:master} with the source, we write the field as
$D_{\kv}=h+u$, where $h$ is a known function that equals the bound field
before and after the switch, and $u$ is the remaining field. We choose $h$ to be
linear in $z$, which leaves a source that can be integrated exactly,
\begin{align}
 h(t)&=G(z)e^{-i\ws t},\notag\\
 G(z)&=g_1+(g_2-g_1)z,
 \qquad
 g_j=\frac{S_0}{\omega_j^2-\ws^2}.
 \label{eq:linz}
\end{align}
Defining $P=\omega_1^2-\ws^2$ and
$Q=\omega_2^2-\omega_1^2$, the source term that remains in the equation for $u$ contains the factor 
\begin{equation}
 S_0-(P+Qz)G(z)=Cz(1-z),
 \qquad C=Q(g_2-g_1).
 \label{eq:identity}
\end{equation}
The factor $z(1-z)$ cancels the Jacobian
$dt=(\tau/2)dz/[z(1-z)]$.  The Green function is built from two
independent solutions of the form of Eq.~\eqref{eq:free-2F1}, and the remaining integrals reduce to
\begin{align}
 &\int_0^1 y^{p-1}(1-y)^{q-1}{}_2F_1(a,b;c;y)\,dy\notag\\
 &\qquad=B(p,q){}_3F_2(a,b,p;c,p+q;1),
 \label{eq:euler}
\end{align}
which gives $A_{\kv}$ and $B_{\kv}$ in closed form (Appendix~\ref{app:closed}).
The closed form agrees with direct integration of Eq.~\eqref{eq:master}, including modes that pass through $\Omega_k=\ws$.

For a fast switch, $\tau\to0$, the amplitudes approach the step-interface
values of Ginzburg and Frank~\cite{ginzburg1946radiation,ginzburg1979several}.
For a slow switch they are exponentially suppressed, because the bound field
follows the changing medium, provided that $\Omega_k(t)$ stays away from
$\ws$ throughout the switch, which is the case considered here [Fig.~\ref{fig:overview}(a)].

\emph{Comparison with full-wave simulations.} Below the Cherenkov threshold,
the angle-integrated forward intensity is constant for fast switching and is
suppressed for slow switching.  Two-dimensional FDTD simulations 
of a moving charge, represented by a line of delayed dipoles (Appendix~\ref{app:fdtd}), 
agree well with the closed form over about three orders of magnitude in intensity
[Fig.~\ref{fig:overview}(d)].  The largest differences appear for the slowest
switches, where the radiation approaches the numerical background.  A plateau
at fast switching followed by a decay was observed in the simulations of
Ref.~\cite{nussupbekov2025probing}. The intensity stays at its step value as long as $\tau|\omega_2-\omega_s|\lesssim1$ and is suppresssed for slower switches.  

\section{Temporal Transition, Cherenkov, Smith-Purcell radiation}
\label{sec:mechanisms}

\begin{figure*}[t]
\centering
\includegraphics[width=\textwidth]{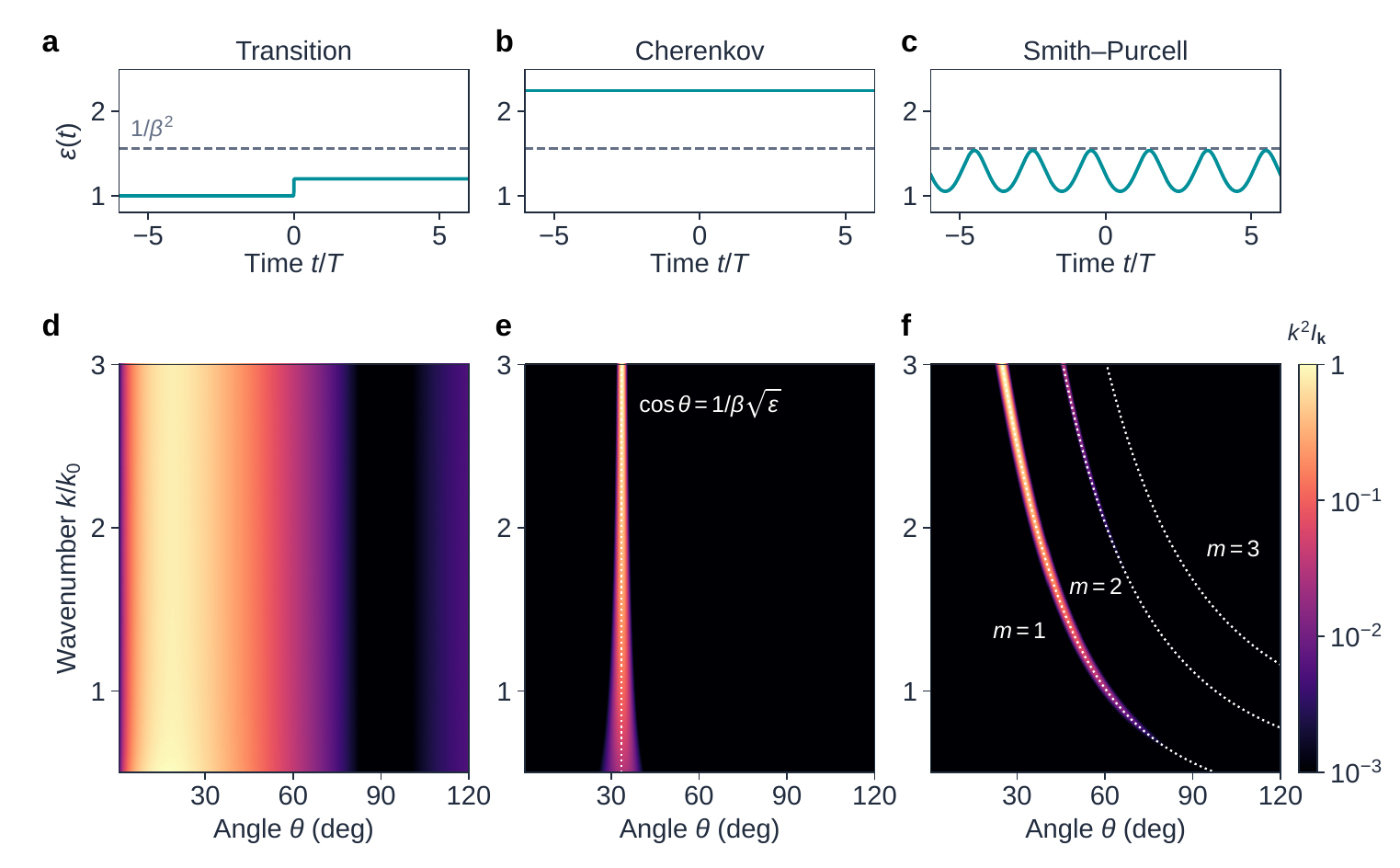}
\caption{\label{fig:mechanisms}%
Three types of free-electron radiation from Eq.~\eqref{eq:master} for the same
electron, $\beta=0.8$.  (a)--(c)~Permittivity versus time: aan abrupt switch 
($\eps:1\to1.2$, the tanh profile of Eq.~\eqref{eq:profile} with $\tau=0.008\,T$),
a constant permittivity ($\eps=2.25$), and a periodic
modulation of $1/\eps$ with period $2T$, where $T=2\pi/ck_0$.  Dashed:
Cherenkov threshold $\eps=1/\beta^2$.
(d)--(f)~Corresponding intensity $k^2I_{\kv}$ versus emission angle and
wavenumber, each normalized to its maximum.  Dotted: the Cherenkov angle in
(e) and Eq.~\eqref{eq:tsp} in (f).}
\end{figure*}

Equation~\eqref{eq:master} contains the medium only through $\eps(t)$.  The
type of radiation is therefore determined by the time dependence of the
permittivity, as Fig.~\ref{fig:mechanisms} shows for a single electron
velocity.  To treat all cases in the same way, we multiply the current of the charge by a
Gaussian window $w(t)=e^{-t^2/2\sigma^2}$ with $\sigma=9.5T$, centered at the
switch.  The source in Eq.~\eqref{eq:master} is then $-\partial_t(wJ)$, and only
the free waves radiated by the charge remain at the end.  Without a switch, the
same calculation at $\eps=1$ gives no radiation.  We characterize the radiation by the forward
intensity $I_{\kv}=|A_{\kv}|^2$ and plot $k^2I_{\kv}$, where the factor $k^2$
accounts for the number of modes at a given wavenumber.

An abrupt switch contains all frequencies and can supply the difference
between $\ws$ and $\omega_2$ for any mode.  The result is temporal transition radiation, which forms a broad forward lobe
with a maximum near $\theta=19^\circ$ and vanishes at $90^\circ$, where
$\ws=0$ [Fig.~\ref{fig:mechanisms}(d)].  The plotted intensity $k^2I_{\kv}$ is nearly
independent of the wavenumber, because an abrupt switch in a nondispersive
medium has no characteristic time scale.  A constant permittivity supplies no
frequency, so a mode is excited only if $\ws=\Omega_k$.  This is the
Cherenkov condition $\cos\theta=1/(\beta\sqrt{\eps})$, and the radiation is confined to a narrow range around one angle  for all wavenumbers, whose width is set by the window [Fig.~\ref{fig:mechanisms}(e)].  A
periodic modulation supplies multiples of its frequency $\Omega_m$, and the
radiation forms narrow lines at
\begin{equation}
 \langle\Omega_k\rangle-\ws=m\Omega_m,\qquad m=1,2,\dots,
 \label{eq:tsp}
\end{equation}
where $\langle\Omega_k\rangle$ is the time average.  This is the temporal
Smith--Purcell condition~\cite{zhu2025smith}, and it relates each angle to
specific wavenumbers as can be seen from Fig.~\ref{fig:mechanisms}(f).  Also, in Fig.~\ref{fig:mechanisms}(d) and Fig.~\ref{fig:mechanisms}(f) the
permittivity stays below the Cherenkov threshold at all times, so this
radiation is produced only by the time variation of the medium.

\section{Dependence on the switching profile}
\label{sec:profile}

\begin{figure*}[t]
\centering
\includegraphics[width=0.9\textwidth]{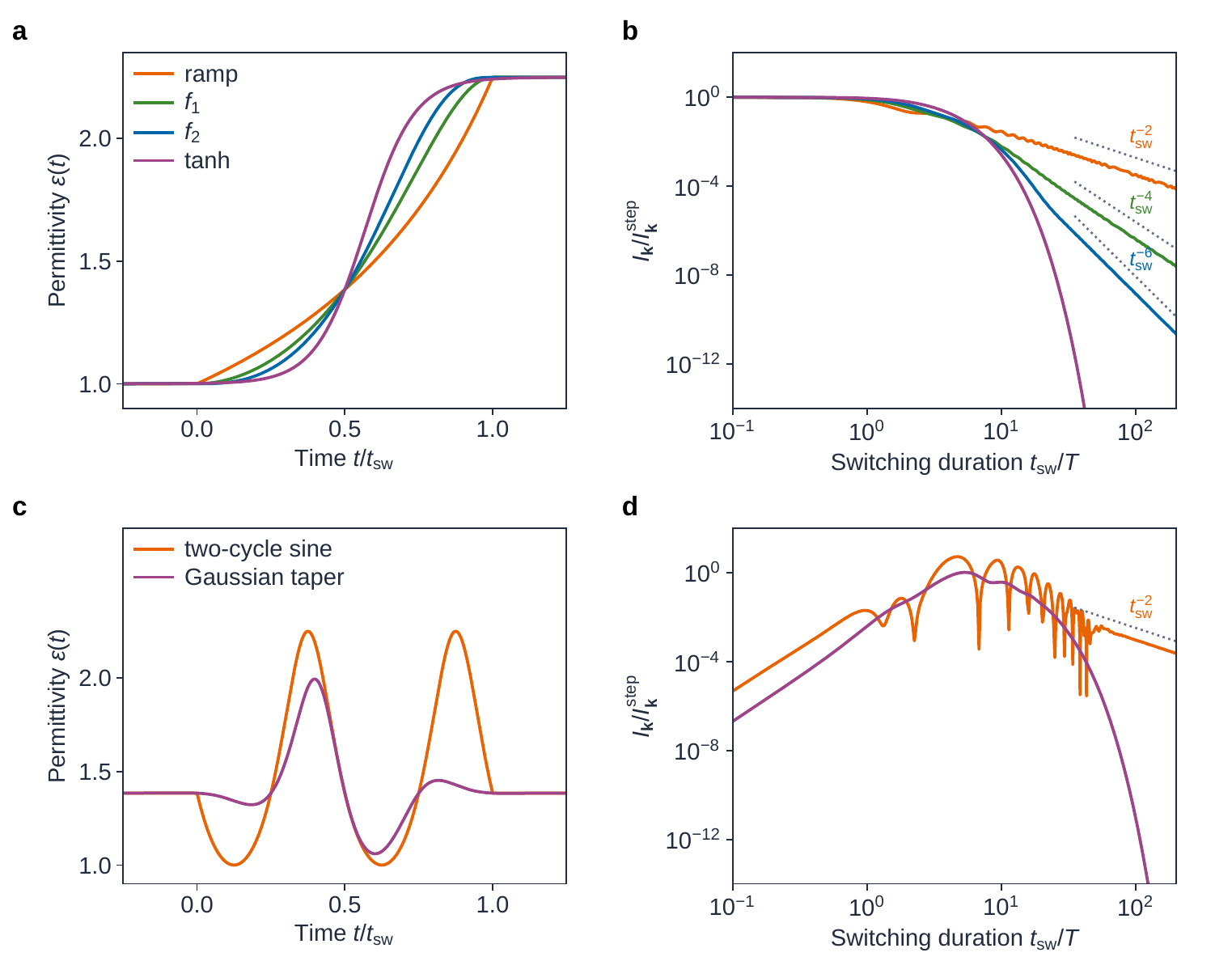}
\caption{\label{fig:profile}%
Dependence of the radiation on the switching profile, for $\beta=0.8$ and
$\theta=60^\circ$ (no resonance crossing), with $T=2\pi/\omega_1$ for $\eps=1$.
(a)~Switches from $\eps_1=1$ to $\eps_2=2.25$ of duration $t_{\rm sw}$
($t_{\rm sw}=6\tau$ for the tanh, centered here at $t_{\rm sw}/2$),
with $f_1$ and $f_2$ the
polynomial profiles defined in the text.
(b)~Radiated intensity versus switching duration for the profiles in (a).
(c)~Modulations that return to the initial permittivity: a two-cycle sine in
$1/\eps$, and the same sine multiplied by a $\sin^2$ or a Gaussian envelope
($t_{\rm sw}$ is six standard deviations).
(d)~Radiated intensity for the modulations in (c).  For the sine and the
$\sin^2$ taper only the upper envelope of the oscillations is drawn at long
durations ($t_{\rm sw}>45T$ and $100T$).  Both intensities are normalized to
the value for an abrupt step $\eps_1\to\eps_2$.  Dotted: power laws of
Eq.~\eqref{eq:powerlaw}.}
\end{figure*}

Equation~\eqref{eq:master} holds for any $\eps(t)$, so we integrate it
directly for other time dependences.  We first compare switches between the
same $\eps_1$ and $\eps_2$ with the same total duration $t_{\rm sw}$ but
increasing smoothness [Fig.~\ref{fig:profile}(a)].  We write
$1/\eps=1/\eps_1+(1/\eps_2-1/\eps_1)f(s)$ with $s=t/t_{\rm sw}$ and use the
linear ramp $f=s$, the polynomials $f_1=3s^2-2s^3$ and
$f_2=10s^3-15s^4+6s^5$, and the tanh profile of Eq.~\eqref{eq:profile}.  The
first three are constant outside $0\le s\le1$, and their first, second and
third derivatives, respectively, jump at the ends.  The tanh has no sharp
start or end, and we take $t_{\rm sw}=6\tau$, an interval that contains
$99.5\%$ of the change.

We normalize the forward intensity $I_{\kv}$ to its value for an abrupt step,
$I_{\kv}^{\rm step}$.  For $t_{\rm sw}\to0$ the field $D_{\kv}$ and its time
derivative are continuous across the step, and Eq.~\eqref{eq:post} gives
\begin{equation}
 I_{\kv}^{\rm step}=\frac{|g_1-g_2|^2}{4}
 \left(1+\frac{\ws}{\omega_2}\right)^2,
 \label{eq:Istep}
\end{equation}
with $g_j$ from Eq.~\eqref{eq:linz}.  For a fast switch all profiles approach
this value, $I_{\kv}/I_{\kv}^{\rm step}\to1$ [Fig.~\ref{fig:profile}(b)].  

For a slow switch the radiation is set by the
smoothness of the profile.  Integrating the first-order amplitude by parts
shows that a jump in the $n$th derivative of $\Omega_k^2$, which scales as
$t_{\rm sw}^{-n}$, gives an amplitude proportional to $t_{\rm sw}^{-n}$.  The
radiated intensity therefore decays as
\begin{equation}
 I_{\kv}\propto t_{\rm sw}^{-2n},
 \label{eq:powerlaw}
\end{equation}
with superposed oscillations from the interference between the start and the
end of the switch.  

This scaling has a simple origin.  Radiation at $\omega_2$ requires the switch
to supply the frequency difference $\omega_2-\ws$ [Fig.~\ref{fig:overview}(b)].  A slow and smooth change
contains almost no such frequencies, so the bound field follows the medium
without radiating.  An abrupt change in one of the derivatives does contain
them, and the radiation then comes from the start and the end of the switch.
The higher the order $n$ of the discontinuous derivative, the weaker this
contribution and the faster the decay.  For $n=1,2,3$ (ramp, $f_1$ and $f_2$)
the intensity scales according to Eq.~\eqref{eq:powerlaw}, as seen in
Fig.~\ref{fig:profile}(b), where the tails of the curves follow the predicted
decay (dotted lines).  The tanh
profile has no discontinuous derivative at any order, so this contribution is
absent and the radiation decays exponentially.  The same argument applies to the time reflectance of a plane wave, where the
switch must supply the frequency difference $2\omega_2$ between the forward
and backward waves.  It
explains why sharp-edged switches sustain temporal reflection at slow
switching, as observed in Ref.~\cite{nussupbekov2025probing}

We next consider modulations that return to the initial permittivity
[Fig.~\ref{fig:profile}(c)],
$1/\eps=1/\eps_i+a\,w(s)\sin(4\pi s)$ with $\eps_i=1.38$ and $a=0.28$, for an
abruptly truncated two-cycle sine ($w=1$) and for a Gaussian envelope $w$.
Unlike a one-way switch, they radiate most at a finite duration
[Fig.~\ref{fig:profile}(d)].  A very short modulation averages out, and a very
slow one is followed by the bound field without radiating.  In between, the
modulation frequency $\Omega_m=4\pi/t_{\rm sw}$ can supply the difference
between the radiated and source frequencies,
\begin{equation}
 \Omega_m\approx\omega_i-\ws,
 \qquad \omega_i=\frac{ck}{\sqrt{\eps_i}},
 \label{eq:modres}
\end{equation}
which gives $t_{\rm sw}\approx4.4T$, close to the main maximum of both curves.
The further maxima of the sine are higher harmonics of this condition,
$m\Omega_m\approx\omega_i-\ws$.  For long durations the sine follows
Eq.~\eqref{eq:powerlaw} with $n=1$ (dotted line), because its slope is
discontinuous at both ends.  The Gaussian envelope removes these
discontinuities, and the radiation decays faster than any power law.

These results hold for modes that do not cross resonance.  For modes that do
($\theta=20^\circ$, not shown), the intensity grows linearly with
$t_{\rm sw}$ for all four switches of Fig.~\ref{fig:profile}(a).  The profile
then enters only through its rate of change at the crossing, not through its
smoothness.

\section{Dispersive medium}
\label{sec:dispersion}

So far, we have considered a nondispersive medium, in which an abrupt temporal switch produces broadband radiation [Fig.~\ref{fig:mechanisms}(d)]. Introducing dispersion adds a characteristic frequency and makes the radiation frequency selective. We consider a Drude medium with a carrier density that increases in time, for example through ionization or photoexcitation. Assuming that the newly generated carriers are initially at rest and neglecting collisions, their current density $\bm J_p$ obeys
\[
\dot{\bm J}_p=\epsilon_0\omega_p^2(t)\bm E,
\]
where the squared plasma frequency $\omega_p^2(t)$ is proportional to the carrier density. Combining this relation with Maxwell's equations gives the following equation for a transverse Fourier component:
\begin{equation}
 \ddot E_{\kv}+\left[c^2k^2+\omega_p^2(t)\right]E_{\kv}
 =\frac{S_0}{\epsilon_0}e^{-i\ws t}.
 \label{eq:drude}
\end{equation}
This equation has the same form as Eq.~\eqref{eq:master}, with $D_{\kv}$ replaced by $\epsilon_0E_{\kv}$ and the natural frequency given by $\Omega_k^2(t)=c^2k^2+\omega_p^2(t)$. For a tanh temporal profile of the carrier density,
\[
\omega_p^2(t)=\omega_{p1}^2+
\left(\omega_{p2}^2-\omega_{p1}^2\right)z(t),
\]
the squared natural frequency $\Omega_k^2(t)$ is likewise linear in $z(t)$, as required by Eq.~\eqref{eq:Omega-linear}. The exact solution derived in Sec.~\ref{sec:exact} therefore applies directly, with the initial and final frequencies given by $\omega_j=(c^2k^2+\omega_{pj}^2)^{1/2}$.

\begin{figure*}[t]
\centering
\includegraphics[width=0.9\textwidth]{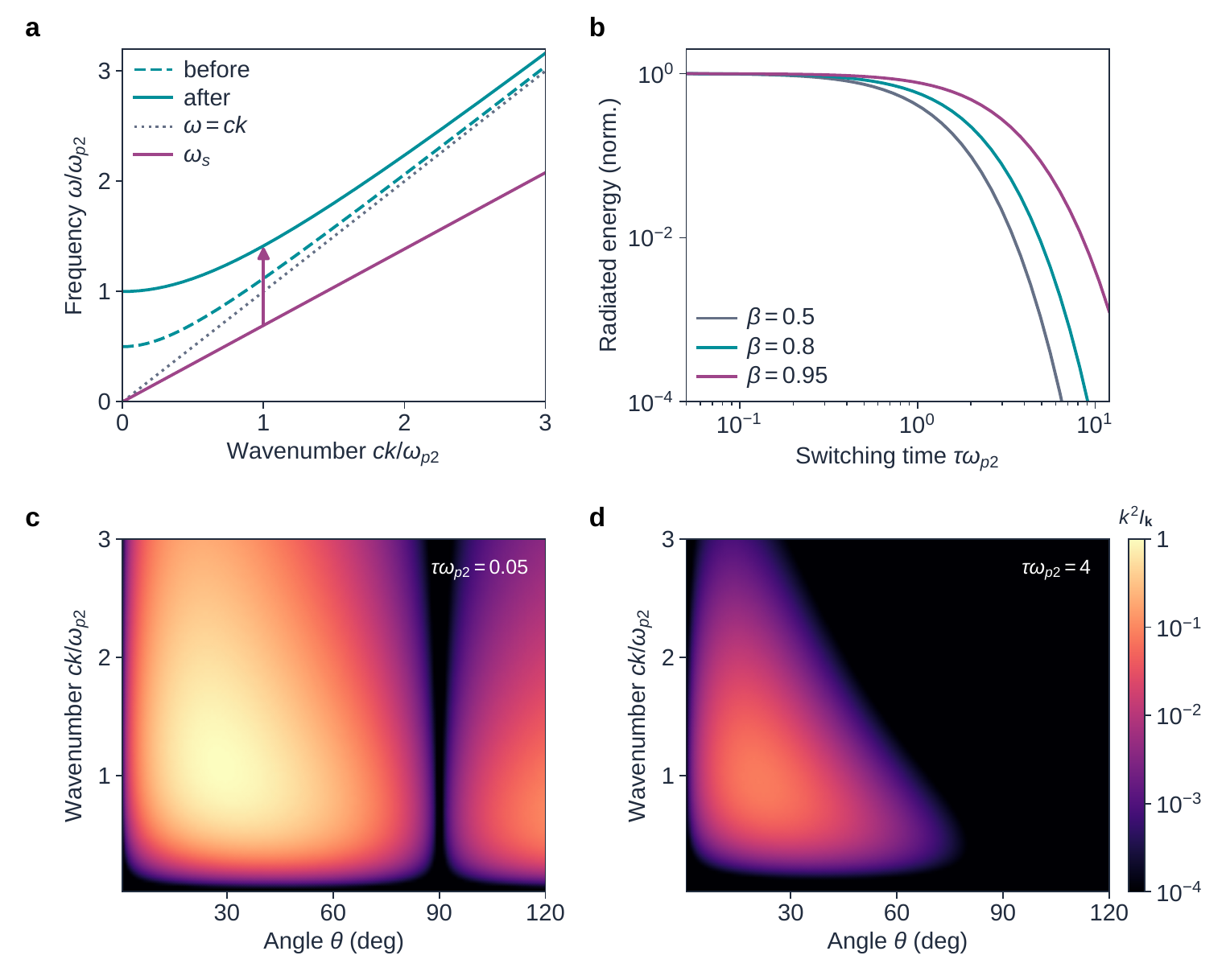}
\caption{\label{fig:drude}%
Drude medium with increasing carrier density, $\omega_{p1}=0.5\,\omega_{p2}$.
(a)~Dispersion before (dashed) and after (solid) the switch, light line in vacuum
(dotted), and source line $\ws=kv\cos\theta$ for $\beta=0.8$ and
$\theta=30^\circ$.  Arrow: conversion of the bound field into radiation at fixed
$k$.  (b)~Radiated energy in the forward half-space versus switching time,
normalized to its value for a fast switch.  (c),(d)~Intensity $k^2I_{\kv}$, with
$I_{\kv}$ defined for $\epsilon_0E_{\kv}$, versus emission angle and wavenumber
for a fast and a slow switch, $\beta=0.8$.  Both are normalized to the maximum of (c).}
\end{figure*}

In this medium the natural frequency always exceeds $ck$, while $\ws<ck$ for any
electron velocity [Fig.~\ref{fig:drude}(a)].  The charge cannot excite a free
wave as long as the density is constant, so there is no Cherenkov radiation and
all of the radiation is produced by the switch.

Unlike in a nondispersive medium, the radiation is concentrated at wavenumbers
near $\omega_{p2}/c$ [Fig.~\ref{fig:drude}(c)].  At short wavelengths,
$ck\gg\omega_{p2}$, the carriers hardly change the natural frequency, and the
bound field is almost unaffected by the switch.  At long wavelengths the source
is weak, because $\ws$ vanishes with $k$, while the emitted frequency cannot fall
below $\omega_{p2}$.  The carrier density thus sets the radiated wavelengths.

For a slow switch the radiation is suppressed as
$e^{-\pi(\omega_1-\ws)\tau}$, apart from a slowly varying factor.  At a
given angle the frequency difference is smallest,
\begin{equation}
 (\omega_1-\ws)_{\min}=\omega_{p1}\sqrt{1-\beta^2\cos^2\theta},
 \label{eq:mindet}
\end{equation}
when the group velocity of the wave equals $v\cos\theta$, the velocity of the
charge along $\kv$.  The wave and the charge then stay together longest.  In the
forward direction this difference is $\omega_{p1}/\gamma$, where
$\gamma=(1-\beta^2)^{-1/2}$.  Slow switching therefore narrows the emission toward
the forward direction [Fig.~\ref{fig:drude}(d)], and fast electrons continue to
radiate at switching times for which the radiation of slower electrons is already
suppressed [Fig.~\ref{fig:drude}(b)].

\section{Discussion}
\label{sec:discussion}

Equation (\ref{eq:master}) reduces radiation in a time-varying medium to a driven oscillator for each wavevector, and its exact solution is confirmed by full-wave simulations.  Radiation appears when
$\eps(t)$ supplies the frequency that separates the bound field of the charge
from the electron-induced free waves.  An abrupt switch supplies all frequencies and gives
transition radiation, whereas a periodic modulation supplies multiples of its
own frequency and gives Smith--Purcell radiation.  For a slow switch the
smoothness of the profile is decisive.  The radiation decays as a power law
if the profile has a discontinuous derivative and exponentially if it is
smooth, so sharp edges sustain it and tapering suppresses it.

In a nondispersive medium an abrupt switch has no preferred wavelength.  In a
Drude medium the plasma frequency provides one, and the carrier density controls
the radiated wavelengths.  The suppression at slow switching depends on
the electron energy, because a fast electron stays longer with the wave it emits.

Several aspects remain open.  The prescribed modulation neglects the energy
exchanged with the mechanism that drives the switch.  Collisions, neglected here, damp the emitted wave.  Finally, the outcoupling of the
radiation into free space requires a finite-geometry calculation.

\section{Conclusion}

We reduce the radiation of a uniformly moving charge in a 
homogeneous, time-varying medium to a driven-oscillator equation for 
each wavevector and obtain an exact solution for a tanh temporal 
profile of the reciprocal permittivity. Full-wave simulations 
confirm the analytical results. The same framework encompasses 
temporal transition, Cherenkov, and Smith--Purcell radiation through 
appropriate temporal variations of the medium. For slow switching, 
the emitted radiation is governed by the smoothness of the temporal 
profile, exhibiting power law suppression for profiles with a 
discontinuous derivative and exponential suppression for analytic 
profiles. We further extend the theory to a Drude medium with time-
dependent carrier density, where the plasma frequency determines the 
radiated wavelengths and higher electron velocities enable emission 
under slower switching. These results establish a unified framework 
for analysing free-electron radiation in time-varying media.

\appendix
\section{Closed-form amplitudes}
\label{app:closed}

With $\omega_\pm = (\omega_2\pm\omega_1)/2$, $P = \omega_1^2-\ws^2$, $Q =
\omega_2^2-\omega_1^2$, $g_j = S_0/(\omega_j^2-\ws^2)$, $\delta g = g_2-g_1$ and
$C = Q\,\delta g$, define
\begin{align}
  K_0 &= C + \frac{4i\ws}{\tau}\,\delta g + \frac{4}{\tau^2}\,\delta g,
  & K_1 &= -\frac{8}{\tau^2}\,\delta g ,
\end{align}
together with $s = i\ws\tau/2$, $\mu = -i\omega_1\tau/2$, $q = 1+\mu-s$,
Wronskian $W = 2i\omega_2$ and prefactor $\Pi = -(\tau/2)/W$.  Writing
\begin{equation}
  \mathcal{E}(a,b,c,p) = B(p,q)\;{}_3F_2\!\left(a,b,p;\,c,\,p{+}q;\,1\right),
\end{equation}
the forward amplitude is obtained on the $\omega_2$ branch,
\begin{align}
  a &= -i\omega_+\tau, \qquad b=1-i\omega_+\tau, \notag\\
  c &= 1-i\omega_2\tau, \qquad
  p_0=1-\tfrac{i}{2}(\omega_2-\ws)\tau, \notag\\
  A_{\kv} &= \Pi\bigl[K_0\mathcal{E}(a,b,c,p_0) \notag\\
  &\hspace{2.0cm}+K_1\mathcal{E}(a,b,c,p_0{+}1)\bigr].
\end{align}
and the backward amplitude on the reflected branch $\omega_2\to-\omega_2$,
\begin{align}
  a' &= i\omega_-\tau, \qquad b'=1+i\omega_-\tau, \notag\\
  c' &= 1+i\omega_2\tau, \qquad
  p_1=1+\tfrac{i}{2}(\omega_2+\ws)\tau, \notag\\
  B_{\kv} &= -\Pi\bigl[K_0\mathcal{E}(a',b',c',p_1) \notag\\
  &\hspace{2.0cm}+K_1\mathcal{E}(a',b',c',p_1{+}1)\bigr].
\end{align}
The expressions follow by writing the two independent homogeneous Epstein
solutions in the variable $z$, constructing the Green function with their
constant Wronskian, and evaluating the residual $z(1-z)$ drive using
Eq.~\eqref{eq:euler}.  This route is regular when the sweep crosses
$\Omega=\ws$ because the subtraction in Eq.~\eqref{eq:linz} never divides by
the instantaneous detuning.

\section{Full-wave simulations}
\label{app:fdtd}

All simulations use Meep~\cite{oskooi2010meep} with $a=1\,\mu$m and $c=1$.
The temporal sweep is implemented by a staircase of pre-built structures,
phased in during the run with \texttt{phase\_in\_material}.  Meep stores
$1/\eps$, so profiles linear in $1/\eps$ are reproduced exactly between the
staircase samples.  Each step must last several time steps, otherwise the
phase-in has no effect.

\emph{Plane waves.}  The cell is one-dimensional and periodic, of length
$\lambda=1.5\,\mu$m, so it holds a single spatial mode.  We use resolution
$400$ and complex fields.  The forward wave is set up through the initial
$D_x$ and $B_y$, with the half-step offset between them included, which
leaves a backward component below $10^{-16}$ in intensity.  After the switch
the field at one point is fitted by linear least squares to
$c_+e^{-i\omega_2t}+c_-e^{i\omega_2t}$, with $\omega_2$ taken from the
discrete dispersion relation, and $R=|c_-/c_+|^2$.

\emph{Moving charge.}  The 2D simulations use resolution $40$ (with $60$ and
$80$ for convergence checks), a square cell with absorbing boundaries, and a
moving charge represented by a line of delayed Gaussian dipoles centered at
$\lambda_{\rm src}=1.5\,\mu$m with $f_{\rm width}=0.1f_{\rm cen}$.  We record
the fields over the whole cell, Fourier transform them in space, and fit the
time trace of each mode $\kv$ after the switch with a driven term at $\ws$ and
free waves at $\pm\omega_2$.  We keep only modes whose beat period
$2\pi/|\omega_2-\ws|$ fits at least six times in the simulation window, and we
normalize by the source spectrum $\widetilde g$ at the driving frequency,
\begin{equation}
 |A_{\kv}|^2_{\rm norm}
 =\frac{|D^{\rm rad}_{\kv}|^2}{\left[|\widetilde g(\ws)|\ws\right]^2}.
 \label{eq:norm}
\end{equation}

The realized $\eps(t)$ is recorded and used as the input of the reduced
theory.  A switched dispersive medium cannot be simulated in the same way,
because the polarization dynamics are not updated when the susceptibility
changes during a run, so the results of Sec.~\ref{sec:dispersion} rest on the
mode equation alone.

\bibliographystyle{apsrev4-2}
\bibliography{bibliography-main}

\end{document}